\documentclass[conference, letterpaper]{IEEEtran}
\IEEEoverridecommandlockouts
\usepackage[switch]{lineno}
\usepackage{cite}
\usepackage{amsmath,amssymb,amsfonts}
\usepackage{algorithmic}
\usepackage{textcomp}
\usepackage{xcolor}
\definecolor{customblue}{HTML}{1A73E8}
\usepackage{float}
\usepackage{graphicx}
\usepackage{makecell}
\usepackage{threeparttable}
\usepackage{booktabs}
\usepackage{multirow}
\usepackage{url}
\usepackage{soul}
\usepackage{hyperref}
\hypersetup{
  colorlinks=true,
  urlcolor=blue,
  citecolor=blue,
  linkcolor=blue
}
\usepackage{tabularx}
\newcolumntype{Y}{>{\centering\arraybackslash}X}
\newcommand{\ket}[1]{\lvert #1\rangle}
\newcommand{\bra}[1]{\langle #1\rvert}

\def\BibTeX{{\rm B\kern-.05em{\sc i\kern-.025em b}\kern-.08em
    T\kern-.1667em\lower.7ex\hbox{E}\kern-.125emX}}

\begin{document}

\title{Revisiting Quantum Autoencoders: How Close Do Trained Circuits Get to the Compression Limit?
\thanks{* Contributed equally to the work}
}

\author{
\IEEEauthorblockN{Sweta*}
\IEEEauthorblockA{\textit{Quantum Research, Wipro Innovation Network}\\ 
\textit{CTO Office, Wipro Limited}\\ 
Bengaluru, India\\ 
sweta.01@wipro.com } 
\and\and\and\and\and\and\and\and\and\and\and\and\and\and\and\and\and\and\and\and\and\and\and\and\and\and\and\and\and\and\and\and\and\and\and\and\and\and\and\and\and\and\and\and\and\and\and\and\and\and\and\and\and\and\and\and\and\and\and\and\and\and\and\and\and\and\and\and\and\and\and\and\and\and\and\and\and\and\and\and\and\and\and\and\and\and\and\and\and\and\and\and\and\and\and\and\and\and\and\and\and\and\and\and\and\and\and\and\and\and\and\and\and\and\and\and\and\and\and\and\and
\IEEEauthorblockN{Akanksha Chougule*}
\IEEEauthorblockA{\textit{Quantum Research, Wipro Innovation Network}\\ 
\textit{CTO Office, Wipro Limited}\\ 
Bengaluru, India\\ 
akanksha.chougule@wipro.com } 
\and\and\and\and\and\and\and\and\and\and\and\and
\IEEEauthorblockN{Anurag K. S. V.} 
\IEEEauthorblockA{\textit{Quantum Research, Wipro Innovation Network}\\ 
\textit{CTO Office, Wipro Limited}\\ 
Bengaluru, India\\ 
anurag.krovvidi@gmail.com } 
\and\and\and\and\and\and\and\and\and\and\and\and\and
\IEEEauthorblockN{Raghavan Solium}
\IEEEauthorblockA{\textit{Quantum Research, Wipro Innovation Network}\\ 
\textit{CTO Office, Wipro Limited}\\ 
Bengaluru, India\\ 
raghavan.solium@wipro.com } 
}

\maketitle

\begin{abstract} 
Quantum autoencoders compress a family of quantum states into fewer qubits by training a parameterised circuit to move redundant information into trash qubits. We revisit the quantum autoencoder of Romero \textit{et al.} on four systems: H$_2$ and H$_4$ molecules and the $2\times1$ and $2\times2$ Fermi-Hubbard models. Both original circuit families are trained with L-BFGS-B and evaluated on unseen test states using trash fidelity, reconstruction fidelity, and energy error. The eigenvalues of the ensemble density matrix of each dataset determine the highest trash fidelity that any encoder can reach, providing a theoretical reference for lossless compression. Our simulations improve upon the results reported by Romero \textit{et al.} across all 18 configurations, with 15 reaching the lossless compression threshold. At higher compression rates, however, the trained circuits remain below the lossless compression threshold for H$_4$ and the $2\times2$ Hubbard model even though the dataset spectra theoretically permit lossless compression. 
\end{abstract}


\section{Introduction}
\label{sec:intro}

Quantum Machine Learning (QML) combines quantum computing and machine learning where, it asks whether quantum systems can learn from data better than classical machine learning. Quantum devices manipulate states in a Hilbert space, which gives access to feature spaces and kernels that are hard to simulate classically~\cite{havlicek2019}. The current quantum hardware has a limited number of qubits, which makes it important to represent quantum information compactly. Whether the goal is to feed data efficiently onto a quantum processor or to store states in limited quantum memory~\cite{schumacher1995}, the necessary information must be kept in as few qubits as possible. 

Classical machine learning solves this problem with autoencoders, neural networks that compresses the input to a low-dimensional state with an encoder and reconstructs it with a decoder. The quantum autoencoder (QAE) carries this idea over to quantum data. The QAE of Romero \textit{et al.}~\cite{romero2017} gives such  compression with a parameterised circuit $\hat U(\theta)$. Since 2017 QML models have been extended in both theory and hardware: the condition for lossless compression has been established~\cite{huang2020lossless}, and the achievable compression rate has been bounded~\cite{ma2023compression, bai2020}, the enhanced-feature QAE improved fidelity at equal quantum cost~\cite{bravoprieto2021}, barren-plateau studies showed why global cost functions are hard to train and motivated local ones~\cite{mcclean2018, cerezo2021}, and the model has since been applied to error correction~\cite{locher2023}, anomaly detection~\cite{tsanomaly2024}, image classification~\cite{qaeimage2025}, and molecular learning~\cite{molqae2025}. On the hardware side, a photonic implementation experimentally compressed qutrits to qubits with low error~\cite{pepper2019}.

Despite this progress, the evaluation in Romero \textit{et al.}~\cite{romero2017} has two limitations, which this paper addresses. The first is \emph{metric completeness}: For molecular hydrogen ($\mathrm{H}_2$), the fidelity error and decoded-state energy error are given but not the trash-state cost function; for the Hubbard and $\mathrm{H}_4$ systems, the cost-function error is given, with no information on fidelity, energy error, and training/testing split, so no directly comparable picture across systems is available. The second is the \emph{range of compression explored}: for $\mathrm{H}_4$ and the $2\times2$ Hubbard model, compression was reported down to rates near the symmetry-predicted subspace size, leaving the regime of more aggressive lossless compression rates~\cite{kyfan1949, ma2023compression} and lossy compression unexplored.

%We address both gaps. 
We reproduce the $\mathrm{H}_2$ benchmark and report our results alongside~\cite{romero2017} under identical metrics, in addition to supplying the cost-function values; for the Hubbard ($2\times1$ and $2\times2$) and $\mathrm{H}_4$ systems we provide the fidelity and energy-error metrics and also add a training/testing split. We use the reported compression rates in~\cite{romero2017} and add more aggressive ones down to a single latent qubit for both the $2\times2$ Hubbard model and $\mathrm{H}_4$. For every dataset, the eigenvalues of its density matrix give the highest trash fidelity any encoder can reach~\cite{huang2020lossless, kyfan1949, ma2023compression}, and we compare each trained circuit with this limit. All configurations are run through both ans\"atze (Circuit~A and Circuit~B) reported in~\cite{romero2017} using a single optimiser (L-BFGS-B) for a reproducible comparison, and the detailed results are provided. A gap between the theoretical compression limit and the compression reached by
experiment is expected~\cite{huang2020lossless, ma2023compression}. The aim of this work is to quantify this gap for each system, circuit and compression rate under a fully specified, reproducible protocol.

In the rest of the paper, Section~\ref{sec:methods} describes the methodology and implementation, Section~\ref{sec:res_and_disc} presents and discusses the results, and Section~\ref{sec:conc} concludes.

\section{Methodology and Implementation Details}
\label{sec:methods}

\subsection{Quantum Autoencoder Foundations}
Let $\ket{\psi_m}$, $m = 1,\dots,M$, be the training states with weights $w_m = 1/M$.
The encoder $\hat U(\theta)$ acts on an $n_o$-qubit register, which splits it into latent
register $L$ of $n_l$ qubits and a trash register $T$ of $n_t \equiv n_o - n_l$ qubits. We write the compression rate as $n_o\to n_l$, following~\cite{romero2017};
for example, $8\to3$ compresses an eight-qubit register into three latent
qubits.
The reduced state of the trash register is defined as
\begin{equation}
  \hat\sigma_m(\theta) = \mathrm{Tr}_{L}\!\left[\hat U(\theta)\ket{\psi_m}\!\bra{\psi_m}\hat U^{\dagger}(\theta)\right].
\end{equation}
The trash fidelity $C$, the cost function of~\cite{romero2017}, is the average probability of finding all trash
qubits in $\ket{0}$,
\begin{equation}
  C(\theta) = \sum_{m} w_m \bra{0}^{\otimes n_t}\hat\sigma_m(\theta)\ket{0}^{\otimes n_t},
\end{equation}
and training minimises the loss
$\mathcal{L}(\theta) = \log_{10}\!\big(1 - C(\theta)\big)$. We report
$-\log_{10}(1 - C)$, which is roughly the number of leading nines in $C$ (because all fidelities are close to 1, counting the number of nines separates them more clearly).
The decoder replaces the trash qubits by $\ket{0}^{\otimes n_t}$ and applies
$\hat U(\theta)^{\dagger}$, giving the density matrix to be,
\begin{equation}
  \hat\tau_m(\theta) = \mathrm{Tr}_{T}\!\left[\hat U(\theta)\ket{\psi_m}\!\bra{\psi_m}\hat U^{\dagger}(\theta)\right],
\end{equation}
\begin{equation}
  \hat\rho^{\mathrm{out}}_m = \hat U^{\dagger}(\theta)\left[\hat\tau_m(\theta)\otimes\big(\ket{0}\!\bra{0}\big)^{\otimes n_t}\right]\hat U(\theta),
\end{equation}
whose average fidelity with the inputs is
\begin{equation}
  \mathcal{F}(\theta) = \sum_m w_m \bra{\psi_m}\hat\rho^{out}_m\ket{\psi_m},
\end{equation}
reported as $-\log_{10}(1 - \mathcal{F})$. For the energy, we define
$\Delta E_m = \mathrm{Tr}[\hat H_m\hat\rho^{out}_m] - E_m$, where $H_m$ is the Hamiltonian of the m-th parameter value and $E_m$ is the exact ground-state
energy, and report its mean absolute error
$\mathrm{\Delta E} = \sum_m w_m \lvert \Delta E_m \rvert$ as
$-\log_{10}(\mathrm{\Delta E})$. The same quantities are evaluated on the testing states,
with equal weights over that set.

\subsection{Quantum Systems and Data}
We used one common protocol for all four systems. One parameter is scanned per class of system (bond length for molecules, $t$ for Hubbard models), giving 50 ground states per system in STO-6G basis. The 6 training points of both classes of systems are the values from~\cite{romero2017}. The first system is the H$_2$ molecule, which needs 4 qubits. We change its bond length from 0.40 to 2.95~\AA{} and train on 0.5, 0.7414, 1.0, 1.5, 2.0 and 2.5~\AA. The second is H$_4$, made of two parallel H$_2$ molecules placed at a distance $d$ from each other,
which needs 8 qubits. We train on $d = 0.6, 1.4, 2.2, 3.0, 3.8$ and $4.6$~bohr and test
on 44 points between 0.70 and 4.50~bohr, each at least 0.1~bohr from the nearest training point. Both H$_2$ and H$_4$ Hamiltonians are in the second-quantised form,
\begin{equation}
\hat H = \sum_{p,q} h_{pq}\, \hat a^{\dagger}_{p} \hat a_{q}
  + \frac{1}{2}\sum_{p,q,r,s} h_{pqrs}\, \hat a^{\dagger}_{p} \hat a^{\dagger}_{q} \hat a_{r} \hat a_{s},
\label{eq:Hmol}
\end{equation}
where $\hat a^{\dagger}_{p}$ ($\hat a_{p}$) creates (annihilates) an electron in spin-orbital $p$,
$h_{pq}$ are the one-electron integrals (kinetic energy and electron--nucleus attraction), and
$h_{pqrs}$ are the two-electron repulsion integrals.

The last two systems are Fermi-Hubbard models~\cite{hubbard1963},
\begin{equation}
\hat H = -t \sum_{\langle i,j\rangle, \sigma}
    \big(\hat a^{\dagger}_{i\sigma} \hat a_{j\sigma} + \hat a^{\dagger}_{j\sigma} \hat a_{i\sigma}\big)
    + U \sum_{i} \hat n_{i\uparrow} \hat n_{i\downarrow},
\label{eq:Hhub}
\end{equation}
where $t$ is the hopping amplitude between neighbouring sites $\langle i,j\rangle$,
$\sigma\in\{\uparrow,\downarrow\}$ is the spin, $U$ is the on-site repulsion, and
$\hat n_{i\sigma}=\hat a^{\dagger}_{i\sigma}\hat a_{i\sigma}$ counts electrons on site $i$ with spin $\sigma$. We work at half filling (one electron per site, $\hat S_z=0$), fix $U=2$, and vary $t$ from 0.9 to 1.1, training on $t = 0.90, 0.94, 0.98, 1.02, 1.06$ and $1.10$. The $2\times1$ hub. lattice is a two-site chain that needs 4 qubits, the $2\times2$ lattice is a four-site plaquette, and needs 8 qubits.

For H$_4$ and Hubbard, the 44 test points lie between the training
points, with 9, 9, 9, 9 and 8 per gap. The test points are our addition and interpretation as per~\cite{romero2017}. For H$_2$, the 44 test points lie on a 0.05~\AA{} grid from 0.40 to 2.55~\AA{} and on a $1/15$~\AA{} grid from 2.55 to 2.95~\AA{}; nine of them lie outside the training range as per~\cite{romero2017}. Both Hamiltonians, Eqs.~\eqref{eq:Hmol} and~\eqref{eq:Hhub}, are mapped to qubits with the Jordan--Wigner transformation~\cite{jordan1928}, so that each spin-orbital becomes one qubit.\\

\begin{figure}[htbp]
  \centering
  \includegraphics[width=\columnwidth]{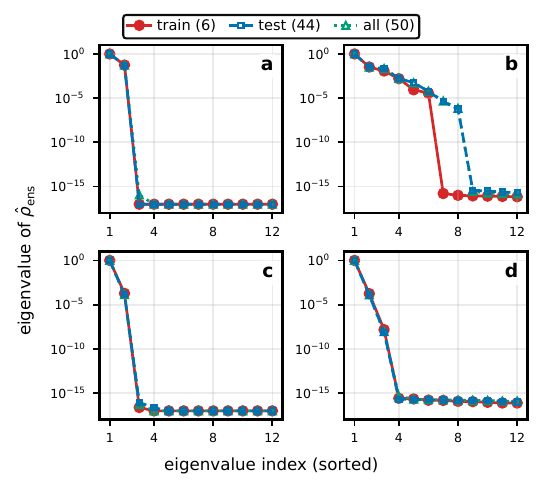}
  \caption{Eigenvalue spectra of the ensemble density matrix. Here the y-axis shows the eigenvalues of $\hat\rho_{\mathrm{ens}}$ (log scale) and the x-axis their index $j$
  (a) $H_2$
    (b) $H_4$
    (c) $2 \times1$ Hubbard
    (d) $2 \times 2$ Hubbard}
  \label{fig:spectrum}
\end{figure}

\subsection{Compressibility Limit}
Before training, we compute the highest trash fidelity that any encoder could reach on a dataset. We collect the $M$ training states
$\ket{\psi_m}$ into a single density matrix,
\begin{equation}
  \hat\rho_{ens} = \sum_{m=1}^{M} w_m \ket{\psi_m}\bra{\psi_m},
  \label{eq:rho}
\end{equation}
with the same weights $w_m$ as in $C$. The eigenvalues of $\hat \rho_{ens}$,
$\lambda_1 \ge \lambda_2 \ge \dots \ge 0$, sum to one, and $\lambda_j$ is the fraction of the dataset that lies along the $j$-th eigenvector. The number of non-zero eigenvalues, $\mathrm{rank}\,\hat\rho_{ens} \le M$, can be interpreted as the number of independent directions the states span.

The encoder keeps $2^{n_l}$ dimensions in the latent register and traces out
everything else to the trash register. The trash fidelity $C$
therefore measures how much of $\hat\rho_{ens}$ fits inside a $2^{n_l}$-dimensional subspace chosen
by $\hat U(\theta)$, and the best any encoder can do is keep the $2^{n_l}$ directions with the largest
eigenvalues~\cite{kyfan1949, ma2023compression}:
\begin{equation}
  C \le C^{\max}(n_l) = \sum_{j=1}^{2^{n_l}} \lambda_j .
  \label{eq:bound}
\end{equation}
Compression can therefore be lossless ($C^{\max}=1$) only when all non-zero eigenvalues
fit, that is, when $n_l \ge \lceil \log_2 \mathrm{rank}\,\hat\rho_{ens} \rceil$~\cite{huang2020lossless}. The testing and full datasets are treated in the same way, each with its own
$\hat\rho_{ens}$, as shown in Fig.~\ref{fig:spectrum}. Evaluating eq.~\eqref{eq:bound} requires a classical description of every state, which is feasible for the small systems studied here.

We define the spare dimension as the difference between the latent-space
dimension and the rank of $\hat{\rho}_{ens}$,
\begin{equation}
    \Delta d_l = 2^{n_l}-\operatorname{rank}\hat{\rho}_{ens} .
    \label{eq:spare_dim}
\end{equation}

\begin{figure}[htbp]
  \centering
  \includegraphics[width= 0.5\textwidth]{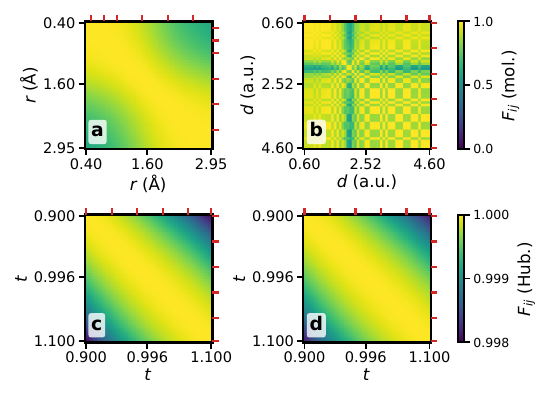}
  \caption{Pairwise fidelity between the ground states of each dataset. (a) H$_2$, with states sorted by bond length $r$ (\AA). (b) H$_4$, sorted by spacing $d$ (a.u.). (c) and (d) the $2\times1$ and $2\times2$ Hubbard models, sorted by hopping $t$.}
  \label{fig:fidelity_map}
\end{figure}

\subsection{Ans\"atze}
We use the two circuits defined in~\cite{romero2017}, both with all-to-all connectivity. Circuit~A (all pairs SU(4)) applies general two-qubit gate (15 parameters) to every qubit pair, $P_A(n_o) = 15\,n_o(n_o-1)/2$. Circuit~B (Controlled general rotations) applies a controlled general rotation on every ordered pair, $P_B(n_o) = 3n_o(n_o-1) + 6n_o$~\cite{romero2017}. Each general two-qubit gate, implemented using three CNOTs~\cite{vatan2004} and each general controlled rotation using two CNOTs, yields the decomposed number of two-qubit gates of
\begin{equation}
N^{\mathrm{CX}}_A(n_o) = \tfrac{3}{2}\,n_o(n_o-1), 
N^{\mathrm{CX}}_B(n_o) = 2\,n_o(n_o-1)
\label{eq:cnot}
\end{equation}
The number of parameters and the number of two-qubit gates grow as
$\mathcal{O}(n_o^2)$. Therefore, for a single repetition of the two circuits, Circuit~A has 90 and 420 parameters and 18 and 84
CNOTs, while Circuit~B has 60 and 216 parameters and 24 and 112 CNOTs, so Circuit~B uses fewer parameters but more two-qubit gates. 

\subsection{Computational Environment}
All systems were run in the same software environment: \texttt{Python~3.13} with
\texttt{NumPy~2.5.1} and \texttt{SciPy~1.18.0}. The molecular Hamiltonians for H$_2$ and H$_4$ were built
with \texttt{PySCF~2.14.0} and \texttt{OpenFermion~1.8.1}, and the two Hubbard Hamiltonians were built with
\texttt{OpenFermion}. All the ground states that were used as data points were found
by exact diagonalisation of the qubit Hamiltonian in the half-filled / neutral, $S_z=0$ sector. The encoder is applied to statevectors by \texttt{NumPy} tensor contraction in
\texttt{complex128}, and $C$, $\mathcal{F}$ and $\Delta E$ are computed exactly. \texttt{Qiskit~2.5.1}
is used to define the circuits and, through \texttt{Operator} and
\texttt{DensityMatrix}, as an independent cross-check of this calculation. The circuit parameters were trained
with the L-BFGS-B optimiser~\cite{byrd1995} in \texttt{SciPy} using central finite-difference gradients with step
size $10^{-8}$.

\subsection{Training Protocol}
Initial parameters are chosen uniformly from $[0, 4\pi)$ and optimised with a fixed optimiser (L-BFGS-B), with at most $10^{4}$ iterations and tolerances of $10^{-15}$ (function) and
$10^{-12}$ (gradient). Each configuration is trained three times from different initial points, following~\cite{romero2017}, and we keep the best of the three runs. The same three seeds (20250217, 20250218, 

\begin{table*}[htbp]
\caption{Training and testing performance of Circuits A and B. Each entry is $-\log_{10}$ of the mean error, with $-\log_{10}$ of the worst- and best-state errors in parentheses (higher is better). $\Delta E$ is in Hartree for H$_2$ and H$_4$ and in model units ($U=2$) for the Hubbard (Hub.) models. Six training and 44 testing states per row. $^{\dagger}$New compression rate, not reported in~\cite{romero2017}.}
\label{tab:stats}
\centering
\scriptsize
\setlength{\tabcolsep}{2.5pt}
\renewcommand{\arraystretch}{1.2}
\begin{tabularx}{\textwidth}{|c|c|c|Y|Y|Y|Y|Y|Y|}
\hline
\multirow{2}{*}{\textbf{Sys.}} & \multirow{2}{*}{\textbf{Circ.}} & \multirow{2}{*}{{\boldmath$n_o\!\to\!n_l$}} & \multicolumn{3}{c|}{\textbf{Training}} & \multicolumn{3}{c|}{\textbf{Testing}} \\
\cline{4-9}
 & & & $-\log_{10}(1\!-\!\mathcal{F})$ & $-\log_{10}(1\!-\!C)$ & $-\log_{10}\Delta E$ & $-\log_{10}(1\!-\!\mathcal{F})$ & $-\log_{10}(1\!-\!C)$ & $-\log_{10}\Delta E$ \\
\hline
\multirow{6}{*}{H$_2$} & \multirow{3}{*}{A} & $4\!\to\!3^{\dagger}$ & 13.17 (12.75--14.07) & 13.47 (13.05--14.36) & 13.53 (13.19--13.95) & 13.04 (12.70--14.09) & 13.34 (13.00--14.37) & 13.43 (13.15--14.01) \\
 &  & $4\!\to\!2^{\phantom{\dagger}}$ & 13.66 (13.34--13.92) & 13.87 (13.55--14.12) & 13.71 (13.45--14.09) & 13.58 (13.26--13.94) & 13.80 (13.47--14.16) & 13.73 (13.37--14.11) \\
 &  & $4\!\to\!1^{\phantom{\dagger}}$ & 12.93 (12.50--14.18) & 13.06 (12.67--14.12) & 13.11 (12.77--14.88) & 12.84 (12.37--14.34) & 12.99 (12.56--14.37) & 13.13 (12.66--14.95) \\
\cline{2-9}
 & \multirow{3}{*}{B} & $4\!\to\!3^{\dagger}$ & 13.97 (13.59--14.49) & 14.22 (13.80--14.75) & 14.21 (13.84--15.65) & 13.88 (13.50--14.61) & 14.11 (13.70--14.88) & 14.22 (13.71--15.65) \\
 &  & $4\!\to\!2^{\phantom{\dagger}}$ & 14.38 (14.18--14.65) & 14.57 (14.41--14.78) & 14.72 (14.29--15.65) & 14.32 (14.07--14.61) & 14.52 (14.31--14.72) & 14.82 (14.22--15.95) \\
 &  & $4\!\to\!1^{\phantom{\dagger}}$ & 15.10 (14.61--16.00) & 15.10 (14.65--16.00) & 14.97 (14.70--15.18) & 14.84 (14.41--16.00) & 14.89 (14.49--16.00) & 15.07 (14.70--16.00) \\
\hline
\multirow{8}{*}{H$_4$} & \multirow{4}{*}{A} & $8\!\to\!7^{\phantom{\dagger}}$ & 11.93 (11.59--12.72) & 12.24 (11.89--13.02) & 11.74 (11.46--12.12) & 11.86 (11.27--12.67) & 12.16 (11.57--12.97) & 11.68 (11.14--12.11) \\
 &  & $8\!\to\!6^{\phantom{\dagger}}$ & 01.92 (01.33--02.85) & 02.20 (01.61--02.97) & 01.76 (01.20--02.13) & 01.77 (00.83--02.82) & 02.02 (01.05--02.96) & 01.60 (00.67--02.23) \\
 &  & $8\!\to\!3^{\dagger}$ & 02.30 (01.96--02.68) & 02.57 (02.21--02.93) & 01.86 (01.30--02.32) & 02.30 (01.62--02.86) & 02.56 (01.88--03.11) & 01.95 (01.31--02.51) \\
 &  & $8\!\to\!1^{\dagger}$ & 01.79 (01.51--02.38) & 01.89 (01.58--02.52) & 01.56 (01.01--02.26) & 01.49 (00.59--02.97) & 01.58 (00.67--03.08) & 01.52 (00.79--02.74) \\
\cline{2-9}
 & \multirow{4}{*}{B} & $8\!\to\!7^{\phantom{\dagger}}$ & 11.96 (11.75--12.79) & 12.26 (12.05--13.08) & 11.79 (11.62--12.26) & 11.93 (11.61--12.72) & 12.23 (11.90--13.01) & 11.76 (11.50--12.22) \\
 &  & $8\!\to\!6^{\phantom{\dagger}}$ & 12.12 (11.94--12.98) & 12.42 (12.24--13.24) & 11.98 (11.87--12.43) & 12.08 (11.78--12.89) & 12.37 (12.06--13.16) & 11.95 (11.74--12.39) \\
 &  & $8\!\to\!3^{\dagger}$ & 02.19 (01.79--03.14) & 02.48 (02.07--03.44) & 02.08 (01.78--02.59) & 02.02 (01.06--03.05) & 02.28 (01.28--03.35) & 01.95 (01.07--02.55) \\
 &  & $8\!\to\!1^{\dagger}$ & 01.76 (01.16--02.74) & 01.77 (01.17--02.79) & 01.73 (01.15--02.57) & 01.59 (00.53--02.80) & 01.60 (00.54--02.89) & 01.85 (01.19--02.56) \\
\hline
\multirow{6}{*}{\shortstack{Hub.\\$2\times1$}} & \multirow{3}{*}{A} & $4\!\to\!3^{\phantom{\dagger}}$ & 11.28 (10.91--12.46) & 11.58 (11.21--12.75) & 10.76 (10.42--11.94) & 11.44 (10.95--13.67) & 11.74 (11.25--13.95) & 10.92 (10.46--13.15) \\
 &  & $4\!\to\!2^{\phantom{\dagger}}$ & 10.77 (10.39--11.79) & 11.05 (10.67--12.08) & 10.43 (10.07--11.47) & 10.93 (10.42--12.57) & 11.21 (10.71--12.87) & 10.59 (10.11--12.30) \\
 &  & $4\!\to\!1^{\phantom{\dagger}}$ & 09.53 (09.13--10.24) & 09.68 (09.29--10.38) & 09.03 (08.66--09.72) & 09.65 (09.16--10.29) & 09.81 (09.33--10.45) & 09.15 (08.69--09.78) \\
\cline{2-9}
 & \multirow{3}{*}{B} & $4\!\to\!3^{\phantom{\dagger}}$ & 13.39 (13.38--13.41) & 13.68 (13.66--13.69) & 13.09 (13.06--13.12) & 13.39 (13.37--13.41) & 13.67 (13.66--13.69) & 13.09 (13.06--13.12) \\
 &  & $4\!\to\!2^{\phantom{\dagger}}$ & 10.74 (10.40--11.68) & 11.01 (10.66--11.96) & 10.37 (10.05--11.27) & 10.89 (10.44--11.94) & 11.16 (10.70--12.24) & 10.51 (10.08--11.49) \\
 &  & $4\!\to\!1^{\phantom{\dagger}}$ & 12.48 (12.41--12.53) & 12.77 (12.68--12.82) & 11.92 (11.84--11.96) & 12.50 (12.42--12.53) & 12.78 (12.69--12.83) & 11.93 (11.85--11.96) \\
\hline
\multirow{8}{*}{\shortstack{Hub.\\$2\times2$}} & \multirow{4}{*}{A} & $8\!\to\!7^{\phantom{\dagger}}$ & 13.63 (13.58--13.67) & 13.93 (13.88--13.96) & 12.90 (12.86--12.95) & 13.64 (13.58--13.70) & 13.93 (13.88--14.00) & 12.90 (12.86--12.94) \\
 &  & $8\!\to\!6^{\phantom{\dagger}}$ & 10.78 (10.76--10.79) & 11.08 (11.07--11.09) & 10.15 (10.11--10.20) & 10.78 (10.77--10.79) & 11.08 (11.07--11.09) & 10.15 (10.11--10.20) \\
 &  & $8\!\to\!2^{\dagger}$ & 03.64 (03.34--04.07) & 03.87 (03.56--04.33) & 02.93 (02.66--03.37) & 03.74 (03.38--04.13) & 03.98 (03.59--04.41) & 03.03 (02.69--03.43) \\
 &  & $8\!\to\!1^{\dagger}$ & 04.70 (04.34--05.86) & 04.85 (04.49--06.02) & 03.98 (03.64--05.12) & 04.86 (04.38--07.06) & 05.01 (04.53--07.27) & 04.13 (03.68--06.25) \\
\cline{2-9}
 & \multirow{4}{*}{B} & $8\!\to\!7^{\phantom{\dagger}}$ & 12.23 (12.22--12.24) & 12.53 (12.52--12.54) & 11.57 (11.53--11.62) & 12.23 (12.22--12.24) & 12.53 (12.52--12.54) & 11.58 (11.53--11.62) \\
 &  & $8\!\to\!6^{\phantom{\dagger}}$ & 02.14 (02.12--02.15) & 02.44 (02.42--02.45) & 01.43 (01.36--01.47) & 02.14 (02.12--02.15) & 02.44 (02.42--02.45) & 01.43 (01.37--01.47) \\
 &  & $8\!\to\!2^{\dagger}$ & 01.92 (01.89--01.94) & 02.16 (02.12--02.18) & 01.26 (01.18--01.32) & 01.93 (01.89--01.95) & 02.16 (02.13--02.18) & 01.26 (01.18--01.32) \\
 &  & $8\!\to\!1^{\dagger}$ & 02.43 (02.35--02.47) & 02.58 (02.50--02.62) & 01.75 (01.70--01.78) & 02.44 (02.36--02.47) & 02.59 (02.50--02.62) & 01.76 (01.70--01.78) \\
\hline
\end{tabularx}
\end{table*}

\noindent 20250219) are used for every configuration. For the molecules, we compress $\mathrm{H}_2$ ($n_o=4$) to $n_l=3$, $2$
and $1$, and $\mathrm{H}_4$ ($n_o=8$) to $n_l=7$, $6$, $3$ and $1$.
For the Hubbard models, we compress the $2\times1$ system ($n_o = 4$) to
$n_l = 3, 2$ and $1$, and the $2\times2$ system ($n_o = 8$) to $n_l = 7, 6, 2$ and $1$.
We call a run \emph{lossless} if $1 - C < 10^{-10}$. Errors are clamped at $10^{-16}$ before the logarithm, so
$-\log_{10}(1-C)$ cannot exceed 16, and values above about 15 are at the
double-precision machine epsilon.

\subsection{Fidelity Evaluation}
The fidelity $\mathcal{F}_m = \bra{\psi_m}\hat\rho^{out}_m\ket{\psi_m} \in [0,1]$ measures how well the autoencoder reconstructs the input state $\ket{\psi_m}$ from its corresponding compressed density matrix output $\hat\rho^{out}_m$. We compute it exactly from the simulated statevector using the trained parameters ${\vec{\theta}}$. We also compute the pairwise fidelity between input states, $F_{ij} = |\langle \psi_i | \psi_j \rangle|^2$, which defines the elements of the overlap Gram matrix (or quantum kernel matrix) shown in Fig.~\ref{fig:fidelity_map}.

\begin{figure*}[htbp]            
\centering
    \centering
    \includegraphics[width=0.98\textwidth]{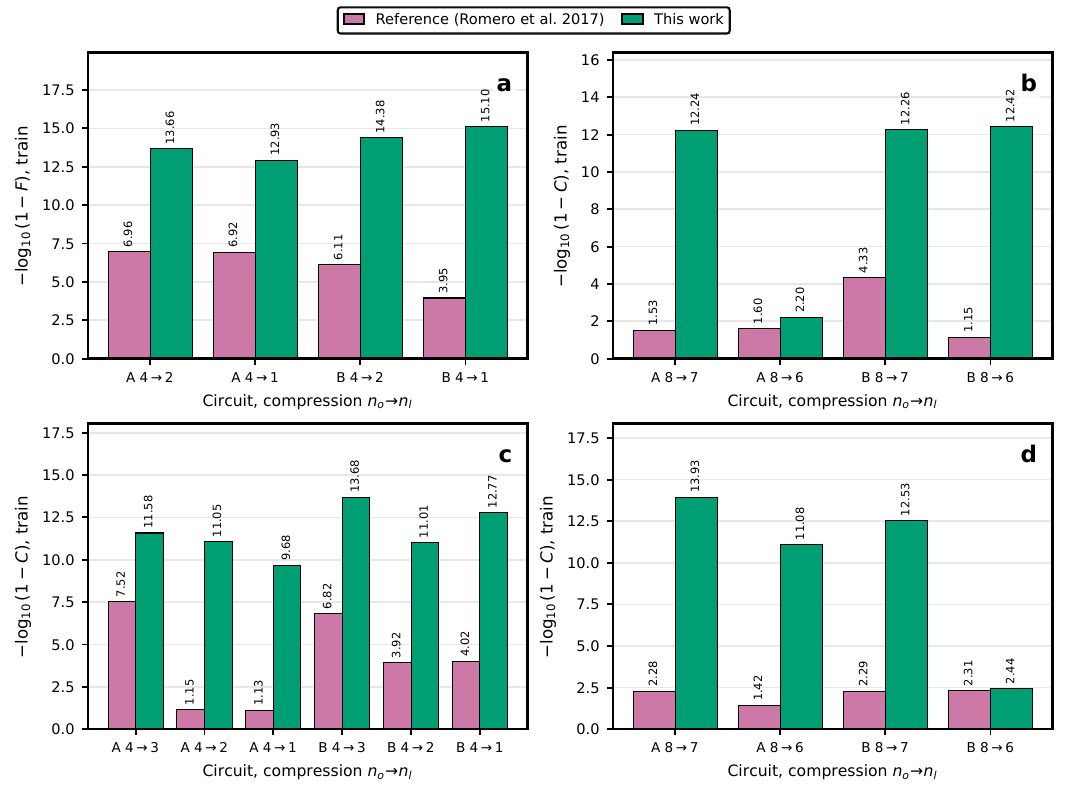}
\caption{Training scores of this work compared with~\cite{romero2017} for each circuit and compression rate. (a)~H$_2$, using $-\log_{10}(1-\mathcal{F})$; (b)~H$_4$; (c)~Hubbard $2\times1$; and (d)~Hubbard $2\times2$, all using $-\log_{10}(1-C)$.}
\label{fig:R2I1}
\end{figure*}

\section{Results and Discussion}
\label{sec:res_and_disc}

Table~\ref{tab:stats} reports the values we got for $\mathcal{F}$, $\Delta E$, and $C$ for each system, circuit, and latent size, on both the training and testing sets. Fig.~\ref{fig:R2I1} compares our training results with the configurations reported in~\cite{romero2017}: $-\log_{10}(1-\mathcal{F})$ for $\mathrm{H}_2$ and $-\log_{10}(1-C)$ for the other three systems. Our runs reach lower errors in all 18 configurations, by 0.13 to 11.65 orders of magnitude, and 15 of the 18 configurations reach the lossless compression threshold.

Building on the circuits of~\cite{romero2017}, Circuit~A now compresses Hub.~$2\times1$ from $n_o=4$ to $n_l=\{2,1\}$ at 11.05 and 9.68 (the latter is at an error of about $2\times10^{-10}$, just above our lossless threshold), and Circuit~B reaches 11.01 and 12.77 respectively. For $\mathrm{H}_4$, Circuit~B reaches 12.26 at $8\to7$ and 12.42 at $8\to6$, while Circuit~A reaches 12.24 for $8\to7$. For Hub.~$2\times2$ we obtain 13.93 (Circuit~A) and 12.53 (Circuit~B) at $8\to7$, and 11.08 with Circuit~A at $8\to6$. The gains are marginal for Circuit~B on the Hub.~$2\times2$ at $8\to6$ ($+0.13$) and Circuit~A on $\mathrm{H}_4$ at $8\to6$ ($+0.60$), indicating the two cases with modest improvements in our runs. As far as~\cite{romero2017} reports, circuits A and B, the optimizer (L-BFGS-B), the central finite-difference gradient with step $10^{-8}$, and the three random restarts are the same in both studies, so the difference may lie in the additional training protocol parameters such as the stopping tolerances and iteration limit (Section~\ref{sec:methods}-F), exact double-precision linear algebra (Section~\ref{sec:methods}-E), and fixed seeds (Section~\ref{sec:methods}-F). Any of these may contribute to the observed differences, but isolating their individual effects is left to future work. To estimate the subspace spanned by the training set,~\cite{romero2017} uses the particle-number symmetry: for the $n_o=8$ systems, counting the basis states with the correct number of electrons allows compression down to $n_l=7$, and further restricting $S_z=0$ (spin symmetry) reduces the basis state count to 36, which allows $n_l=6$. Further studies in this area~\cite{kyfan1949, ma2023compression} showed that the highest trash fidelity any encoder can reach is set by the eigenvalues of $\hat{\rho}_{ens}$ of the dataset, as shown in eq.~\eqref{eq:bound}. For H$_2$ and both Hubbard models, the testing and ensemble of all states have the same
rank as the training set, so the training set spans the full family. For H$_4$, the
testing and ensemble of all states have a saturated rank of 8, compared with 6 for the training set
(Fig.~\ref{fig:spectrum}b), so the training set does not span the full family. The two additional
eigenvalues are of order $10^{-6}$--$10^{-7}$, and since
$\lceil\log_2 8\rceil = \lceil\log_2 6\rceil = 3$, the lossless bound
$n_l \ge 3$ holds for all H$_4$ cases. Lossless compression is therefore allowed at every compression rate for $\mathrm{H}_2$ and Hub.~$2\times1$, for $n_l\ge3$ on $\mathrm{H}_4$, and for $n_l\ge2$ on Hub.~$2\times2$.

At $n_o=4$, for $\mathrm{H}_2$, both circuits compress to $n_l=1$, the largest lossless compression that the eq.~\eqref{eq:bound} limit allows. At $n_o=8$, where the theoretical limit allows lossless compression, the new compression rates introduced in this work fall short. The best values of $-\log_{10}(1-C)$ are 2.57 and 3.87 for $\mathrm{H}_4$ at $8\to3$ and Hub.~$2\times2$ at $8\to2$ respectively, using Circuit~A on the training dataset, suggesting a local minimum and a gap that is probably more related to how well the circuits can be trained than a limit set by the dataset.

Furthermore, an analysis of $\Delta d_l$ as per eq.~\eqref{eq:spare_dim} reveals that a positive value does not guarantee successful lossless compression. For example, while $\mathrm{H}_{4}$ at $8\to6$ has a $\Delta d_l$ of 58 and allows Circuit~A to reach 2.20, both $\mathrm{H}_{2}$ and Hub.~$2\times1$ at $4\to1$ succeed despite having a $\Delta d_l$ of 0. In addition, each circuit is stronger on different systems, where Circuit~A is better on Hub.~$2\times2$ whereas Circuit~B is better on $\mathrm{H}_4$, as shown in Fig.~\ref{fig:R2I1}, suggesting that factors beyond expressivity via parameter count contribute to lossless compression. For $\mathrm{H}_4$ at $8\to3$, all three seeds converged, so this shortfall is not caused by too few iterations; for the Hub.~$2\times2$ model at $8\to2$, all three seeds reached the $10^4$-iteration limit, so a longer optimisation may narrow that gap. Finally, as the reported values are best-of-three runs, they indicate what the circuits can reach, and checking the reliability of these circuits and understanding the larger variations between input seeds are subject to future study.

The chemical accuracy threshold ($1.6\times10^{-3}$~Ha, $-\log_{10}\Delta E\ge2.80$) is reached by every $\mathrm{H}_2$ configuration and, on $\mathrm{H}_4$, by both circuits at $8\to7$ and by Circuit~B at $8\to6$. It is not reached by Circuit~A at $8\to6$, where the error is about $1.7\times10^{-2}$~Ha, nor by either circuit at $8\to3$ and $8\to1$. In all cases the energy error follows the trend of $\mathcal{F}$ and $C$.

Whether lossless or lossy compression is appropriate
depends on the application; storage or state transfer may require near-lossless compression~\cite{schumacher1995}, whereas for molecular states, achieving chemical accuracy between the decoded state and the corresponding reference may suffice, and for classification or anomaly detection~\cite{tsanomaly2024, qaeimage2025} only task-relevant features need to be preserved.

\section{Conclusion}
\label{sec:conc}
We revisit the QAE introduced by~\cite{romero2017} on $\mathrm{H}_2$, $\mathrm{H}_4$, and the $2\times1$ and $2\times2$ Hubbard models, using both the ans\"atze and L-BFGS-B. We report $-\log_{10}(1-\mathcal{F})$, $-\log_{10}(1-C)$, and $-\log_{10}\Delta E$ on the training and testing sets for all systems and compression rates (Table~\ref{tab:stats}). We extend the results by first checking the theoretical lossless compression bound and then comparing the trained circuits with the highest trash fidelity allowed by the eigenvalues of $\hat{\rho}_{ens}$ of the dataset. We improve upon the results of~\cite{romero2017} across all 18 configurations, by 0.13 to 11.65 orders of magnitude, and 15 configurations reach the lossless compression threshold. The model, optimizer, and gradient scheme match~\cite{romero2017}; the remaining differences may contribute to the improvements over the original rates, with a detailed per-factor analysis left to future work.

In extension to the compression rates studied in~\cite{romero2017}, we test more aggressive compression. At these aggressive rates, no circuit reaches the lossless compression threshold for $\mathrm{H}_4$ or the Hub.~$2\times2$, although the theoretical lossless compression bound of the data allows it ($8\to3$ for $\mathrm{H}_4$ and $8\to2$ for Hub.~$2\times2$). This gap between the theoretical limit and the implementation suggests that a deeper exploration of the interplay between the choice of ansatz, optimizer, and the corresponding expressivity and trainability in avoiding local minima and achieving lossless compression needs further study. In addition, testing the QAE models on quantum hardware remains a major direction for future work as current quantum hardware scales towards fault-tolerant application-scale quantum (FASQ) computing.

\section*{Acknowledgement}

The authors thank the CTO Office at Wipro for providing the computing resources, infrastructure, and institutional support that made this work possible. We are grateful to the leadership for their continuous encouragement and support throughout this work. We also thank our peers within the Wipro Innovation Network for insightful discussions, feedback, and collaborative support.

\section*{Data Availability}

The data supporting this work, including input ground states and Hamiltonians, ensemble spectra and pairwise fidelities, trained-circuit results, validation outputs, and computational provenance, are publicly available in Zenodo (Version 1.0.0; DOI: \href{https://doi.org/10.5281/zenodo.24993494}{10.5281/zenodo.24993494}) \cite{sweta2026revisitingquautoencdata}.

\bibliographystyle{IEEEtran}
\bibliography{references}

@article{havlicek2019,
    title={Supervised learning with quantum-enhanced feature spaces},
    author={Havl{\'\i}{\v{c}}ek, Vojt{\v{e}}ch and C{\'o}rcoles, Antonio D. and Temme, Kristan and Harrow, Aram W. and Kandala, Abhinav and Chow, Jerry M. and Gambetta, Jay M.},
    journal={Nature}, volume={567}, pages={209--212}, year={2019},
    doi={10.1038/s41586-019-0980-2} 
}

@article{pepper2019,
  title = {Experimental Realization of a Quantum Autoencoder: The Compression of Qutrits via Machine Learning},
  author = {Pepper, Alex and Tischler, Nora and Pryde, Geoff J.},
  journal = {Phys. Rev. Lett.},
  volume = {122},
  issue = {6},
  pages = {060501},
  numpages = {5},
  year = {2019},
  publisher = {American Physical Society},
  doi = {10.1103/PhysRevLett.122.060501},
}

@article{bravoprieto2021,
doi = {10.1088/2632-2153/ac0616},
year = {2021},
publisher = {IOP Publishing},
volume = {2},
number = {3},
pages = {035028},
author = {Bravo-Prieto, Carlos},
title = {Quantum autoencoders with enhanced data encoding},
journal = {Machine Learning: Science and Technology}
}

@article{cerezo2021,
   title={Cost function dependent barren plateaus in shallow parametrized quantum circuits},
   volume={12},
   ISSN={2041-1723},
   DOI={10.1038/s41467-021-21728-w},
   number={1},
   journal={Nature Communications},
   publisher={Springer Science and Business Media LLC},
   author={Cerezo, M. and Sone, Akira and Volkoff, Tyler and Cincio, Lukasz and Coles, Patrick J.},
   year={2021},
   pages={1791} 
}

@article{locher2023,
   title={Quantum Error Correction with Quantum Autoencoders},
   volume={7},
   ISSN={2521-327X},
   DOI={10.22331/q-2023-03-09-942},
   journal={Quantum},
   publisher={Verein zur Forderung des Open Access Publizierens in den Quantenwissenschaften},
   author={Locher, David F. and Cardarelli, Lorenzo and Müller, Markus},
   year={2023},
   pages={942} 
}

@article{tsanomaly2024,
   title={Applying quantum autoencoders for time series anomaly detection},
   volume={7},
   ISSN={2524-4914},
   DOI={10.1007/s42484-025-00285-1},
   journal={Quantum Machine Intelligence},
   publisher={Springer Science and Business Media LLC},
   author={Frehner, Robin and Stockinger, Kurt},
   year={2025},
   pages={59} 
}

@article{qaeimage2025,
   title={Quantum autoencoders for image classification},
   volume={7},
   ISSN={2524-4914},
   DOI={10.1007/s42484-025-00297-x},
   number={2},
   journal={Quantum Machine Intelligence},
   publisher={Springer Science and Business Media LLC},
   author={Asaoka, Hinako and Kudo, Kazue},
   year={2025},
   pages={71} 
}

@article{molqae2025,
  title  = {MolQAE: Quantum Autoencoder for Molecular Representation Learning},
  journal = {arXiv:2505.01875},
  author = {Yi Pan and Hanqi Jiang and Wei Ruan and Dajiang Zhu and Xiang Li and Yohannes Abate and Yingfeng Wang and Tianming Liu},
  year   = {2025}
}

@article{huang2020lossless,
   title={Realization of a quantum autoencoder for lossless compression of quantum data},
   volume={102},
   ISSN={2469-9934},
   DOI={10.1103/physreva.102.032412},
   number={3},
   journal={Physical Review A},
   publisher={American Physical Society (APS)},
   author={Huang, Chang-Jiang and Ma, Hailan and Yin, Qi and Tang, Jun-Feng and Dong, Daoyi and Chen, Chunlin and Xiang, Guo-Yong and Li, Chuan-Feng and Guo, Guang-Can},
   year={2020},
   pages={032412} 
}

@article{ma2023compression,
   title={On compression rate of quantum autoencoders: Control design, numerical and experimental realization},
   volume={147},
   ISSN={0005-1098},
   DOI={10.1016/j.automatica.2022.110659},
   journal={Automatica},
   publisher={Elsevier BV},
   author={Ma, Hailan and Huang, Chang-Jiang and Chen, Chunlin and Dong, Daoyi and Wang, Yuanlong and Wu, Re-Bing and Xiang, Guo-Yong},
   year={2023},
   pages={110659} 
}

@article{romero2017,
author = {Romero, Jonathan and Olson, Jonathan P. and Aspuru-Guzik, Al{\'a}n},
title = {{Quantum autoencoders for efficient compression of quantum data}},
journal = {Quantum Science and Technology},
volume = {2},
number = {4},
pages = {045001},
doi = {https://doi.org/10.1088/2058-9565/aa8072},
year = {2017}
}

@article{mcclean2018,
   title={Barren plateaus in quantum neural network training landscapes},
   volume={9},
   ISSN={2041-1723},
   DOI={10.1038/s41467-018-07090-4},
   number={1},
   journal={Nature Communications},
   publisher={Springer Science and Business Media LLC},
   author={McClean, Jarrod R. and Boixo, Sergio and Smelyanskiy, Vadim N. and Babbush, Ryan and Neven, Hartmut},
   year={2018},
   pages={4812} 
}

@article{bai2020,
   title={Quantum compression of tensor network states},
   volume={22},
   ISSN={1367-2630},
   DOI={10.1088/1367-2630/ab7a34},
   number={4},
   journal={New Journal of Physics},
   publisher={IOP Publishing},
   author={Bai, Ge and Yang, Yuxiang and Chiribella, Giulio},
   year={2020},
   pages={043015} 
}

@article{vatan2004,
   title={Optimal quantum circuits for general two-qubit gates},
   volume={69},
   ISSN={1094-1622},
   DOI={10.1103/physreva.69.032315},
   number={3},
   journal={Physical Review A},
   publisher={American Physical Society (APS)},
   author={Vatan, Farrokh and Williams, Colin},
   year={2004},
   pages={032315} 
}

@article{schumacher1995,
   title={Quantum coding},
   volume={51},
   DOI={10.1103/PhysRevA.51.2738},
   number={4},
   journal={Physical Review A},
   publisher={American Physical Society (APS)},
   author={Schumacher, Benjamin},
   year={1995},
   pages={2738--2747} 
}

@article{kyfan1949,
   title={On a theorem of {W}eyl concerning eigenvalues of linear transformations {I}},
   volume={35},
   DOI={10.1073/pnas.35.11.652},
   number={11},
   journal={Proceedings of the National Academy of Sciences},
   author={Fan, Ky},
   year={1949},
   pages={652--655} 
}

@article{hubbard1963,
   title={Electron correlations in narrow energy bands},
   volume={276},
   DOI={10.1098/rspa.1963.0204},
   number={1365},
   journal={Proceedings of the Royal Society of London. Series A},
   author={Hubbard, J.},
   year={1963},
   pages={238--257} 
}

@article{jordan1928,
   title={{{\"U}ber das Paulische {\"A}quivalenzverbot}},
   volume={47},
   DOI={10.1007/BF01331938},
   journal={Zeitschrift f{\"u}r Physik},
   author={Jordan, P. and Wigner, E.},
   year={1928},
   pages={631--651} 
}

@article{byrd1995,
   title={A limited memory algorithm for bound constrained optimization},
   volume={16},
   DOI={10.1137/0916069},
   number={5},
   journal={SIAM Journal on Scientific Computing},
   author={Byrd, Richard H. and Lu, Peihuang and Nocedal, Jorge and Zhu, Ciyou},
   year={1995},
   pages={1190--1208} 
}

@article{sweta2026revisitingquautoencdata,
  author = {Sweta and Akanksha, Chougule and Anurag, K. S. V. and Solium, Raghavan},
  title = {{Data and results for: Revisiting Quantum Autoencoders: How Close Do Trained Circuits Get to the Compression Limit?}},
  journal = {Zenodo},
  year = {2026},
  doi = {10.5281/zenodo.24993494}
}

\end{document}